\pdfoutput=1
\documentclass[11pt]{article}

\PassOptionsToPackage{dvipsnames}{xcolor}
\usepackage[preprint]{acl}

\usepackage{times}
\usepackage{latexsym}
\usepackage{amsmath}
\usepackage{amssymb}
\usepackage[T1]{fontenc}
\usepackage[utf8]{inputenc}
\usepackage{microtype}
\usepackage{inconsolata}
\usepackage{graphicx}
\usepackage{tikz}
\usetikzlibrary{arrows.meta,calc,shadows,decorations.text}
\usepackage{fontawesome5}
\usepackage{pifont}

\DeclareRobustCommand{\filleddiamondmark}{\ensuremath{\text{\ding{117}}}}
\DeclareRobustCommand{\opencirclemark}{%
    \ensuremath{\vcenter{\hbox{\scalebox{0.7}{$\bigcirc$}}}}%
}
\DeclareRobustCommand{\openplusmark}{%
    \ensuremath{\vcenter{\hbox{%
                \tikz[x=0.7ex,y=0.7ex]{%
                    \draw[line width=0.4pt,fill=white]
                    (-1,-0.33) -- (-0.33,-0.33) -- (-0.33,-1) -- (0.33,-1)
                    -- (0.33,-0.33) -- (1,-0.33) -- (1,0.33) -- (0.33,0.33)
                    -- (0.33,1) -- (-0.33,1) -- (-0.33,0.33) -- (-1,0.33) -- cycle;
                }%
            }}}%
}

\title{Short Branching: Revealing Early Resolvability\\in Software Engineering Agents}

\author{
  \textbf{Minjae Gwon\textsuperscript{1}\thanks{Equal contribution.}},
  \textbf{Minseok Kim\textsuperscript{1}\footnotemark[1]},
  \textbf{Taesoo Kim\textsuperscript{2,3}},
  \textbf{Sangdon Park\textsuperscript{1,4}}
\\[0.3em]
  \textsuperscript{1}Department of Computer Science and Engineering, POSTECH, Republic of Korea \\
  \textsuperscript{2}Georgia Institute of Technology, USA \\
  \textsuperscript{3}Microsoft, USA \\
  \textsuperscript{4}Graduate School of Artificial Intelligence, POSTECH, Republic of Korea
\\[0.3em]
  {\normalsize\texttt{\{minjae.gwon,minseokk,sangdon\}@postech.ac.kr, taesoo@gatech.edu}}
}

\begin{document}
\maketitle
\suppressfloats[t]

\begin{abstract}
    Software engineering agents incur additional costs as exploration continues, but further exploration does not always lead to better outcomes.
    We introduce \emph{short branching}, a diagnostic method that samples short, edit-only continuations from intermediate states without further code inspection or testing.
    We analyze 444 rollouts on 111 SWE-rebench issues using mini-SWE-agent with GPT-5.6 Sol, Gemini 3.8 Flash, and DeepSeek V4 Flash, and Codex with GPT-5.6 Sol.
    In 54.6\% of the 251 resolved rollouts, short branching reveals resolving paths shorter than the path to the first resolving base patch.
    Among 193 rollouts that end unresolved, 13 previously contained a resolving patch.
    Short branching finds resolving patches in 19 additional rollouts that never produced one.
    Through case studies, we categorize behaviors associated with delayed resolution and missed resolving opportunities, including repeated inspection, editing mistakes, and tests that miss issue requirements.
    Short branching reveals opportunities to improve the efficiency of software engineering agents and enables a more detailed and systematic analysis of how resolving opportunities are missed.
\end{abstract}

\section{Introduction}\label{section:introduction}

\begin{figure}[t]
    \centering
    \resizebox{\columnwidth}{!}{\input{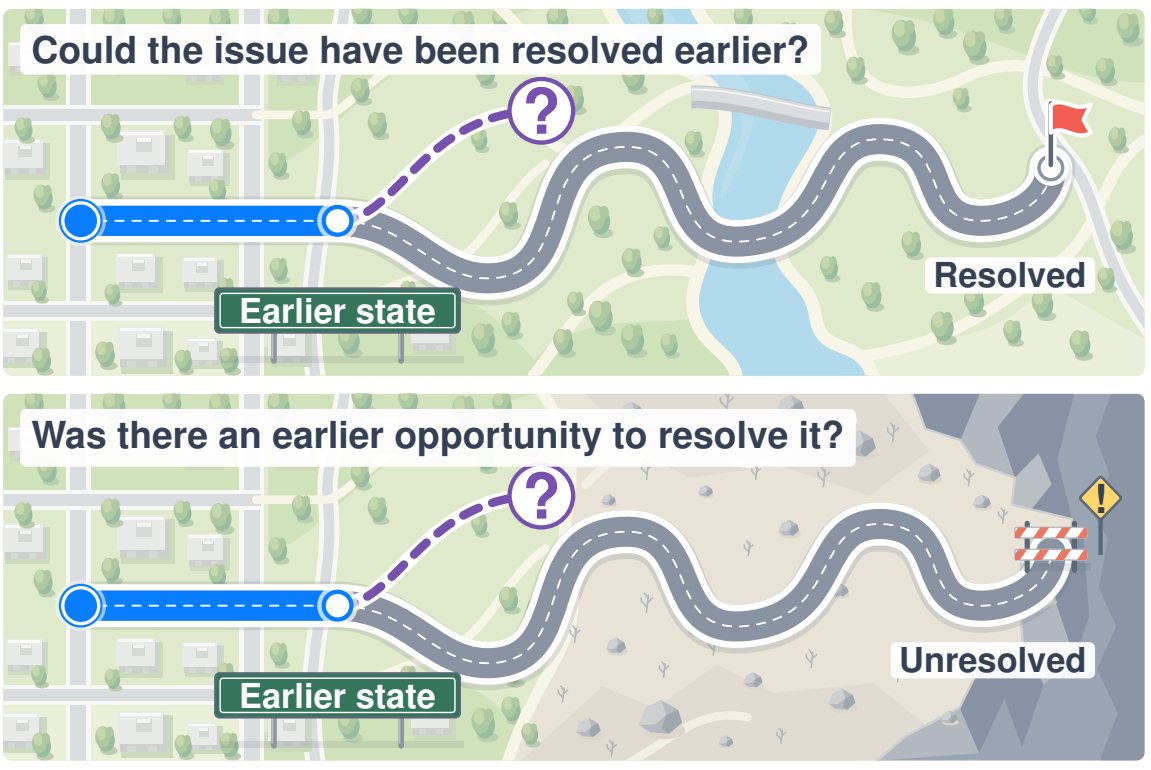}}
    \caption{Final outcomes leave earlier resolving opportunities unknown. Solid roads show the agent's actual execution, ending in a resolving patch (flag) or an unresolved outcome (barrier). Dashed paths ending in question marks ask whether the information available at an earlier state could support producing a resolving patch. Road lengths are schematic.}\label{figure:ideal-case}
\end{figure}

\begin{figure}[!t]
    \centering
    \includegraphics[width=\columnwidth]{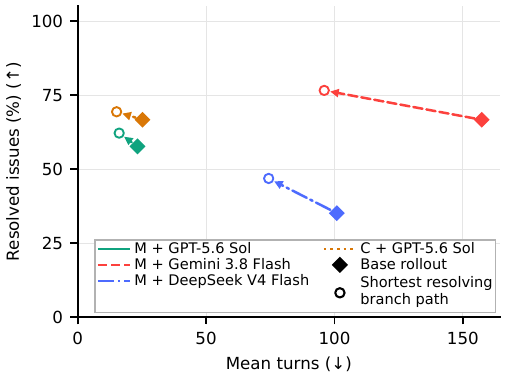}
    \caption{Short branching reveals shorter resolving paths and additional resolved issues. $\filleddiamondmark$ shows the mean full base rollout length and final resolution rate. $\opencirclemark$ uses the shortest resolving branch path in each rollout. Path length counts both the base turns before branching and the branch turns to a resolving patch. Rollouts without a resolving branch contribute their full base length \mbox{to the mean}. M and C denote mini-SWE-agent and Codex.}\label{figure:cost-vs-performance}
\end{figure}

Running a software engineering agent for longer incurs additional cost, but does not guarantee that the issue will be resolved~\citep{gao2026morewithless}.
Extended exploration may also lengthen and pollute the context with irrelevant information, potentially degrading the performance~\citep{shi2023distracted,liu2024lost}.
We ask whether resolved rollouts could have reached a resolving patch sooner, and whether unresolved rollouts had earlier opportunities to resolve the issue (Figure~\ref{figure:ideal-case}).

Evaluating the final patch does not answer these questions.
Benchmarks such as SWE-bench evaluate only the final submitted patch~\citep{jimenez2024swebench}.
One possible approach is to evaluate intermediate states of the rollout. However, these evaluations consider the patches the agent actually produced, not whether the agent could have resolved the issue by producing a patch at a given state.

We introduce \emph{short branching} to test whether an intermediate state supports a resolving patch without further exploration.
We call the agent's original execution the \emph{base rollout}.
At each state of the base rollout, we start short branches from copies of the repository state and interaction history.
We call each starting state a \emph{branch point}.
In each branch, the same model attempts to resolve the issue by editing files without inspecting additional code or running tests.
We evaluate their patches with the benchmark verifier.
A resolving branch patch shows that the issue could be resolved from that branch point.

Short branching reveals both shorter resolving paths and resolving patches absent from the base rollout.
We study 444 base rollouts on 111 issues from \texttt{SWE-rebench-07-2026} using mini-SWE-agent with GPT-5.6 Sol, Gemini 3.8 Flash, and DeepSeek V4 Flash, and Codex with GPT-5.6 Sol, all with knowledge cutoffs or release dates before the benchmark snapshot date (Table~\ref{table:rollout-length}).
In all 251 resolved rollouts, the shortest resolving branch path is shorter than the full base rollout.
These paths average 45.0\% of the full base rollout length (Figure~\ref{figure:cost-vs-performance}).
In 137 of these rollouts, the branch path is also shorter than the path to the first resolving base patch.
Among the 193 unresolved rollouts, short branching finds resolving patches in 19 rollouts whose base rollouts never produce one.
Case studies across both groups reveal repeated inspection, editing mistakes, and local tests that \mbox{miss issue requirements}.

Short branching provides a way to study both efficiency and failure in software engineering agents.
In resolved rollouts, it identifies shorter resolving paths and helps organize the analysis of additional work before resolution.
In unresolved rollouts, it distinguishes losing an existing resolving patch from failing to produce one despite an observed resolving branch.
These comparisons guide a more detailed and systematic analysis of the actions through which agents delay resolution or \mbox{miss resolving opportunities}.

\section{Related Work}\label{section:related-work}

\paragraph{Software Engineering Agents and Evaluation.}
Existing evaluations measure the outcomes and progress of the executions an agent follows.
SWE-bench evaluates issue resolution through tests~\citep{jimenez2024swebench}.
SWE-agent studies interfaces for repository interaction, while Agentless uses a fixed sequence of localization, patch generation, and validation~\citep{yang2024sweagent,xia2025agentless}.
AgentBoard extends evaluation beyond final outcomes by measuring incremental progress in multi-turn interactions~\citep{ma2024agentboard}.
Our study asks whether resolved rollouts could have reached a resolving patch sooner, and whether rollouts that end unresolved contained earlier opportunities to resolve the issue.

\paragraph{Intermediate-State Assessment and Branching.}
Sampled continuations can assess an intermediate state by showing which outcomes are reachable from it.
Math-Shepherd uses the existence or fraction of correct continuations to construct process supervision for mathematical reasoning~\citep{wang2024mathshepherd}.
LATS and SWE-Search use branching and feedback to guide tree search~\citep{zhou2024language,antoniades2025swesearch}.
We use short, edit-only continuations as retrospective diagnostic probes of resolving opportunities along the original rollout.

\paragraph{Agent Termination.}
Early agent termination methods control turn budgets or use prior experience to stop patch generation and selection~\citep{gao2026morewithless,guo2026eet}.
Other work studies exit instructions and completion verification for embodied agents~\citep{lu2025runaway}.
CaRT evaluates intermediate prefixes and learns stopping decisions from counterfactual examples~\citep{liu2025cart}.
Our focus is diagnostic: we compare patches already present in a rollout with resolving patches found through edit-only continuations.
This comparison distinguishes delayed patch generation from losing a resolving patch or failing to produce one despite an \mbox{observed resolving continuation}.

\section{Short Branching}\label{section:method}

We introduce \emph{short branching}, which samples short, edit-only continuations from intermediate states.
We restrict these continuations to file edits so that the agent attempts a patch without \mbox{gathering additional information}.

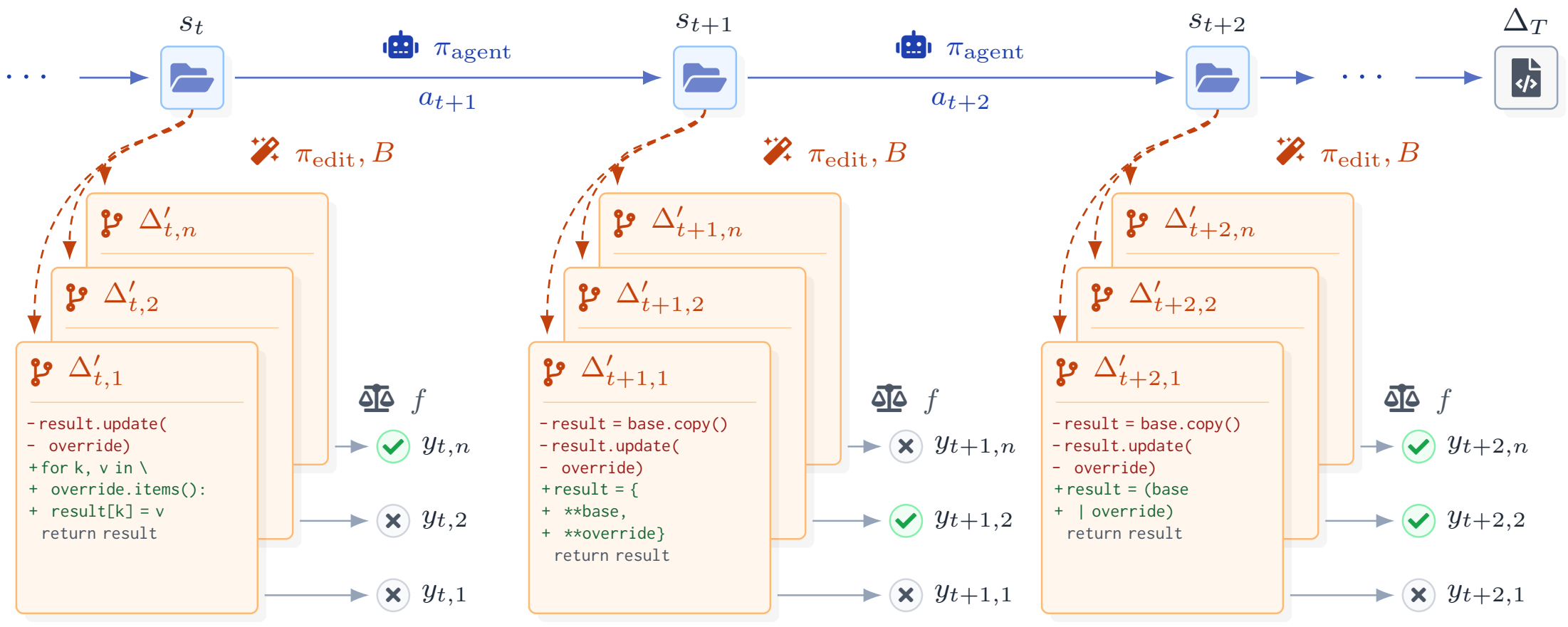
\begin{figure*}[t]
    \centering
    \resizebox{\textwidth}{!}{\begingroup
\def\branchGroupSeparation{5.1cm}%
\def\branchOutcomeColumn{3.75cm}%
\def\branchCardWidth{2.4cm}%
\def\branchCardHeight{2.7cm}%
\def\branchCardPadding{0.14cm}%
\def\branchCardHeaderHeight{0.6cm}%
\pgfmathsetlengthmacro{\branchCardStackStep}{\branchCardHeaderHeight+\branchCardPadding}%
\pgfmathsetlengthmacro{\branchCardBodyWidth}{\branchCardWidth-2*\branchCardPadding}%
\def\branchSampleLayout{n/0.7/0,2/0.35/1,1/0/2}%
\begin{tikzpicture}[>=Latex, shadow xshift=0.25mm, shadow yshift=-0.25mm]
    \definecolor{agentmain}{HTML}{1E40AF}
    \definecolor{agentlight}{HTML}{F0F6FF}
    \definecolor{agentborder}{HTML}{93C5FD}
    \definecolor{branchmain}{HTML}{C2410C}
    \definecolor{branchlight}{HTML}{FFF7ED}
    \definecolor{branchborder}{HTML}{FDBA74}
    \definecolor{successmain}{HTML}{16A34A}
    \definecolor{successlight}{HTML}{F0FDF4}
    \definecolor{successborder}{HTML}{86EFAC}
    \definecolor{failmain}{HTML}{4B5563}
    \definecolor{faillight}{HTML}{F9FAFB}
    \definecolor{failborder}{HTML}{D1D5DB}
    \definecolor{textdark}{HTML}{1F2937}
    \definecolor{textmid}{HTML}{4B5563}
    \definecolor{textlight}{HTML}{94A3B8}
    \definecolor{diffadd}{HTML}{166534}
    \definecolor{diffdel}{HTML}{991B1B}

    \tikzset{
        state node/.style={draw=agentborder, fill=agentlight, rounded corners=2pt, inner sep=2pt, line width=0.5pt, minimum size=0.62cm, drop shadow={opacity=0.06}},
        state label/.style={font=\fontsize{9}{10}\selectfont, text=textdark, anchor=south, inner sep=3pt},
        action arrow/.style={->, line width=0.55pt, draw=agentmain!75, shorten >=3pt, shorten <=3pt},
        action label/.style={font=\fontsize{8}{9}\selectfont, text=agentmain, fill=white, inner sep=2pt},
        branch arrow/.style={->, line width=0.55pt, draw=branchmain, dash pattern=on 2.5pt off 1.8pt, shorten >=2pt},
        branch label/.style={font=\sffamily\fontsize{8}{9}\selectfont, text=branchmain, align=left, anchor=west},
        patch card/.style={draw=branchborder, fill=branchlight, rounded corners=2pt, line width=0.5pt, inner sep=0pt, outer sep=0pt, minimum width=\branchCardWidth, minimum height=\branchCardHeight, anchor=north west, drop shadow={opacity=0.08}},
        patch header/.style={anchor=west, inner sep=0pt, font=\sffamily\fontsize{8}{9}\selectfont, text=branchmain},
        patch body/.style={anchor=north west, inner sep=0pt, font=\fontsize{5.2}{6.2}\selectfont, align=left, text=textmid, text width=\branchCardBodyWidth},
        patch rule/.style={draw=branchborder!75, line width=0.3pt},
        verifier arrow/.style={->, draw=textlight, line width=0.5pt, shorten <=2pt, shorten >=2pt},
        verifier label/.style={text=textmid, font=\sffamily\fontsize{8}{10}\selectfont, align=center},
        outcome/.style={circle, inner sep=0pt, minimum size=0.32cm, line width=0.5pt, font=\fontsize{6}{6}\selectfont},
        outcome resolved/.style={outcome, draw=successborder, fill=successlight, text=successmain},
        outcome unresolved/.style={outcome, draw=failborder, fill=faillight, text=failmain},
        outcome label/.style={anchor=west, text=textdark, font=\fontsize{8}{9}\selectfont, inner sep=3pt},
    }

    \newcommand{\removedLine}[1]{{\color{diffdel}\texttt{-\,#1}}}
    \newcommand{\addedLine}[1]{{\color{diffadd}\texttt{+\,#1}}}
    \newcommand{\contextLine}[1]{{\color{textmid}\texttt{\;\;#1}}}

    \foreach \groupname/\turnlabel/\sampleoutcomes [count=\groupindex from 0, remember=\groupname as \previousgroup] in {
    current/t/{1/unresolved/\faTimes,2/unresolved/\faTimes,n/resolved/\faCheck},
    next/{t+1}/{1/unresolved/\faTimes,2/resolved/\faCheck,n/unresolved/\faTimes},
    later/{t+2}/{1/unresolved/\faTimes,2/resolved/\faCheck,n/resolved/\faCheck}} {
    \pgfmathsetlengthmacro{\groupshift}{\groupindex*\branchGroupSeparation}
    \begin{scope}[xshift=\groupshift]
        \node[state node] (state-\groupname) at (1.75,0) {\textcolor{agentmain!65}{\faFolderOpen}};
        \node[state label] at (state-\groupname.north) {$s_{\turnlabel}$};
        \node[branch label] at (2.20,-0.74) {\faMagic\; $\pi_{\mathrm{edit}}, B$};

        \foreach \sample/\cardleft/\cardlayer in \branchSampleLayout {
            \pgfmathsetlengthmacro{\cardtop}{-1.15cm-\cardlayer*\branchCardStackStep}
            \coordinate (card-origin-\groupname-\sample) at (\cardleft,\cardtop);
            \draw[branch arrow] (state-\groupname.south)
            .. controls (1.75,-0.60) and (\cardleft+0.18,-0.60)
            .. ($(card-origin-\groupname-\sample)+(0.18,0)$);
        }

        \foreach \sample/\cardleft/\cardlayer in \branchSampleLayout {
            \node[patch card] (patch-\groupname-\sample) at (card-origin-\groupname-\sample) {};
            \node[patch header] (patch-icon-\groupname-\sample) at ($(patch-\groupname-\sample.north west)+(\branchCardPadding,-0.5*\branchCardHeaderHeight)$) {\faCodeBranch};
            \node[patch header, xshift=\branchCardPadding] at (patch-icon-\groupname-\sample.east) {$\Delta'_{\turnlabel,\sample}$};
            \draw[patch rule] ($(patch-\groupname-\sample.north west)+(\branchCardPadding,-\branchCardHeaderHeight)$)
            -- ($(patch-\groupname-\sample.north east)+(-\branchCardPadding,-\branchCardHeaderHeight)$);
        }
        \node[verifier label, yshift=0.65cm] at (\branchOutcomeColumn,0 |- patch-\groupname-n.south east) {\faBalanceScale\; $f$};

        \foreach \sample/\resultstyle/\resultsymbol in \sampleoutcomes {
            \coordinate (evaluation-start) at ($(patch-\groupname-\sample.south east)+(0,0.18)$);
            \node[outcome \resultstyle] (outcome-\groupname-\sample) at (\branchOutcomeColumn,0 |- evaluation-start) {\resultsymbol};
            \draw[verifier arrow] (evaluation-start) -- (outcome-\groupname-\sample.west);
            \node[outcome label] at (outcome-\groupname-\sample.east) {$y_{\turnlabel,\sample}$};
        }

        \ifnum\groupindex=0
            \coordinate (first-state) at (state-\groupname.west);
        \else
            \draw[action arrow] (state-\previousgroup.east) -- (state-\groupname.west)
            node[action label, midway, above=2pt] {\faRobot\; $\pi_{\mathrm{agent}}$}
            node[action label, midway, below=2pt] {$a_{\turnlabel}$};
        \fi
        \coordinate (last-state) at (state-\groupname.east);
    \end{scope}
    }

    \node[text=agentmain] (previous-states) at ($(first-state)+(-1.3,0)$) {$\cdots$};
    \node[text=agentmain] (later-states) at ($(last-state)+(1.15,0)$) {$\cdots$};
    \node[state node, draw=textlight, fill=black!3] (final-base-patch) at ($(later-states)+(1.6,0)$) {\textcolor{textmid}{\faFileCode}};
    \node[state label] at (final-base-patch.north) {$\Delta_T$};
    \draw[action arrow] (previous-states.east) -- (first-state);
    \draw[action arrow] (last-state) -- (later-states.west);
    \draw[action arrow] (later-states.east) -- (final-base-patch.west);

    \node[patch body] at ($(patch-current-1.north west)+(\branchCardPadding,-\branchCardStackStep)$) {
    \removedLine{result.update(}\\
    \removedLine{\;\;override)}\\
    \addedLine{for k, v in \textbackslash}\\
    \addedLine{\;\;override.items():}\\
    \addedLine{\;\;result[k] = v}\\
    \contextLine{return result}
    };
    \node[patch body] at ($(patch-next-1.north west)+(\branchCardPadding,-\branchCardStackStep)$) {
        \removedLine{result = base.copy()}\\
        \removedLine{result.update(}\\
        \removedLine{\;\;override)}\\
        \addedLine{result = \{}\\
        \addedLine{\;\;**base,}\\
        \addedLine{\;\;**override\}}\\
        \contextLine{return result}
    };
    \node[patch body] at ($(patch-later-1.north west)+(\branchCardPadding,-\branchCardStackStep)$) {
        \removedLine{result = base.copy()}\\
        \removedLine{result.update(}\\
        \removedLine{\;\;override)}\\
        \addedLine{result = (base}\\
        \addedLine{\;\;| override)}\\
        \contextLine{return result}
    };
    \path let
    \p1=(current bounding box.south west),
    \p2=(current bounding box.north east),
    \n1={max(\x2-\x1+8pt,8*(\y2-\y1+8pt)/3)},
    \n2={3*\n1/8}
    in
    coordinate (branch-canvas-center) at (current bounding box.center)
    coordinate (branch-canvas-south-west) at ($(branch-canvas-center)-(\n1/2,\n2/2)$)
    coordinate (branch-canvas-north-east) at ($(branch-canvas-center)+(\n1/2,\n2/2)$);
    \pgfresetboundingbox
    \path[use as bounding box] (branch-canvas-south-west) rectangle (branch-canvas-north-east);
\end{tikzpicture}%
\endgroup%
}
    \caption{Short branching from base states. Each state yields $n$ edit-only branches with budget $B$ each (orange), while the base rollout (blue) continues to its final patch $\Delta_T$. Stacked cards show sampled patches $\Delta'_{t,1},\Delta'_{t,2},\ldots,\Delta'_{t,n}$; each is evaluated separately to obtain $y_{t,i}=f(x,\Delta'_{t,i})$.}\label{figure:short-branching}
\end{figure*}

\subsection{Problem Formulation}

We model the agent's execution as an episodic Markov decision process (MDP), $\mathcal{M}=(\mathcal{S},\mathcal{A},P,f,d_0)$.
Here, $\mathcal{S}$ is the state space, $\mathcal{A}$ is the action space, $P$ is the transition kernel, $f$ is the benchmark verifier, and $d_0$ is the initial-state distribution over issues and repositories.
For issue $x$, the state is $s_t=(x,c_t,h_t)$, where $c_t$ is the repository state and $h_t$ is the interaction history.
A \emph{turn} consists of one model response and its associated tool results.
An action $a_t\in\mathcal{A}$ is the model response, including any tool calls it contains.
The transition executes these calls, updates the repository, and appends the response and tool results to the interaction history.
We index $s_t$ by the number of turns already completed, so the initial state is $s_0$.

A \emph{base rollout} is the trajectory generated by the agent policy $\pi_{\mathrm{agent}}$ from the initial state to termination.
A \emph{base state} is any state along this trajectory.
Starting from $s_0\sim d_0$, the policy samples $a_t\sim\pi_{\mathrm{agent}}(\cdot\mid s_{t-1})$.
The resulting trajectory is $\tau=(s_0,a_1,s_1,\ldots,a_T,s_T)$, where $T$ is the number of turns until the agent terminates or reaches the maximum turn limit.
We use a naive probing method that extracts $\Delta_t$, the repository diff relative to the initial repository state, for each state $s_t \in \tau$.
The verifier returns $f(x,\Delta_t)\in\{0,1\}$.
A patch is a \emph{resolving patch} if it passes the benchmark verifier, $f(x,\Delta_t)=1$.
The base rollout is \emph{resolved} if $f(x,\Delta_T)=1$ and \emph{unresolved} otherwise.

\subsection{Short Branching}

After each recorded base turn $t$, we sample $n$ short branches from the base state $s_t$ to test whether the agent can resolve the issue using the information available at that state (Figure~\ref{figure:short-branching}).
We call $s_t$ the \emph{branch point}.
Each branch starts from a separate copy of the repository state and interaction history at the branch point.
The branch policy $\pi_{\mathrm{edit}}$ uses the same model as $\pi_{\mathrm{agent}}$, with tools restricted to file edits.
Each branch receives a budget of $B$ turns.
If an edit fails, the model can use the error message to retry within this budget.
The branch ends when the first file edit completes without error or the budget is exhausted.
Let $\Delta'_{t,i}$ denote the repository diff at the end of branch $i$, relative to the initial repository.
We evaluate this final patch to obtain the branch outcome $y_{t,i}=f(x,\Delta'_{t,i})$.
A branch is \emph{resolved} if $y_{t,i}=1$ and \emph{unresolved} otherwise.
A resolved branch may retain a resolving patch inherited from the base state.
Branch edits and messages do not alter the base rollout.

\emph{Reliability} measures how consistently sampled branches resolve the issue from the same branch point.
We calculate it as the fraction of the $n$ branches that resolve the issue within budget $B$:
\begin{equation}\label{eq:reliability}
    \rho_{n,B}(s_t)=\frac{1}{n}\sum_{i=1}^{n}y_{t,i},
\end{equation}
which was not available through the naive probing method.

\subsection{Resolving Paths}

We compare resolving path lengths to determine whether branching reaches a resolving patch in fewer turns than the base rollout.
All path lengths count turns from the initial repository.
We write $\rho(s_t)$ for $\rho_{n,B}(s_t)$.
The length to the first resolving base patch, identified by the naive probing method, is $t_{\mathrm{base}}=\min_t\{\,t\mid f(x,\Delta_t)=1\,\}$.
For a branch point with $\rho(s_t)>0$, let $j(s_t)$ be the number of turns executed by the shortest resolved branch from $s_t$, with $1\leq j(s_t)\leq B$.
The length of the shortest resolving branch path is $t_{\mathrm{branch}}=\min_t\{\,t+j(s_t)\mid\rho(s_t)>0\,\}$.
The earliest branch point with a resolved branch is $t_{\mathrm{root}}=\min_t\{\,t\mid\rho(s_t)>0\,\}$.
For a reliability threshold $q$, $t_{\mathrm{branch}}$ uses the condition $\rho(s_t)\geq q$ in place of $\rho(s_t)>0$.

\section{Experiments}\label{section:experiment}

We evaluate four agents: mini-SWE-agent with GPT-5.6 Sol, Gemini 3.8 Flash, and DeepSeek V4 Flash, and Codex with GPT-5.6 Sol (Table~\ref{table:rollout-length}).
Each base rollout has a budget of 250 turns.
We sample $n=4$ short branches at each recorded base state, with a budget of $B=4$ turns per branch.
Appendices~\ref{appendix:computational-resources}--\ref{appendix:short-branches} detail the dataset, model settings, runtime environment, implementations, and sampling and evaluation rules.

\begin{table}[t]
    \centering
    \fontsize{8}{9.5}\selectfont
    \setlength{\tabcolsep}{2pt}
    \begin{tabular}{@{}lccrr@{}}
        \hline
                                &            & Reasoning & \multicolumn{1}{c}{Mean}  & \multicolumn{1}{c}{Range}   \\[-1pt]
        Agent / Model           & Date       & effort    & \multicolumn{1}{c}{turns} & \multicolumn{1}{c}{(turns)} \\
        \hline
        mini-SWE-agent                                                                                             \\
        \quad GPT-5.6 Sol       & Feb. 2026  & Medium    & 23.30                     & [9, 56]                     \\
        \quad Gemini 3.8 Flash  & March 2026 & Medium    & 157.34                    & [27, 250]                   \\
        \quad DeepSeek V4 Flash & April 2026 & High      & 100.91                    & [7, 250]                    \\
        Codex                                                                                                      \\
        \quad GPT-5.6 Sol       & Feb. 2026  & Medium    & 25.25                     & [9, 83]                     \\
        \hline
    \end{tabular}
    \caption{Agent and model settings and recorded base rollout lengths across 111 issues per agent. Dates indicate the knowledge cutoff date for GPT-5.6 Sol and Gemini 3.8 Flash and the release date for DeepSeek V4 Flash.}\label{table:rollout-length}
\end{table}

\subsection{Shorter Paths in Resolved Rollouts}\label{subsection:research-question-1}

Of the 444 base rollouts, 251 terminate with a resolving patch.
This subsection analyzes these \mbox{251 resolved rollouts}.

\subsubsection{Branches Reach Resolving Patches Earlier}

All 251 resolved rollouts have a resolving branch path shorter than the base rollout: $t_{\mathrm{branch}}<T$.
In 137 of these rollouts (54.6\%), the shortest resolving branch path is also shorter than the path to the first resolving base patch: $t_{\mathrm{branch}}<t_{\mathrm{base}}$.

Across all resolved rollouts, the shortest resolving branch path length averages 45.0\% of the full base rollout length, measured by $t_{\mathrm{branch}}/T$.
The corresponding ratio for the path to the first resolving base patch, $t_{\mathrm{base}}/T$, averages 54.0\%.
Table~\ref{table:successful-state-lengths} reports the branch path lengths by agent, together with turn counts and variation.

Short branching reveals that all resolved rollouts have a resolving branch path shorter than the full base rollout.
In 54.6\% of resolved rollouts, the shortest resolving branch path is also shorter than the path to the first resolving base patch.
These shorter paths are visualized in Figure~\ref{figure:cost-vs-performance}.
Section~\ref{subsection:remaining-turns} examines what the base agent does in the remaining turns after the earliest branch point with a resolved branch.

\begin{figure*}[t]
    \centering
    \includegraphics[width=\textwidth]{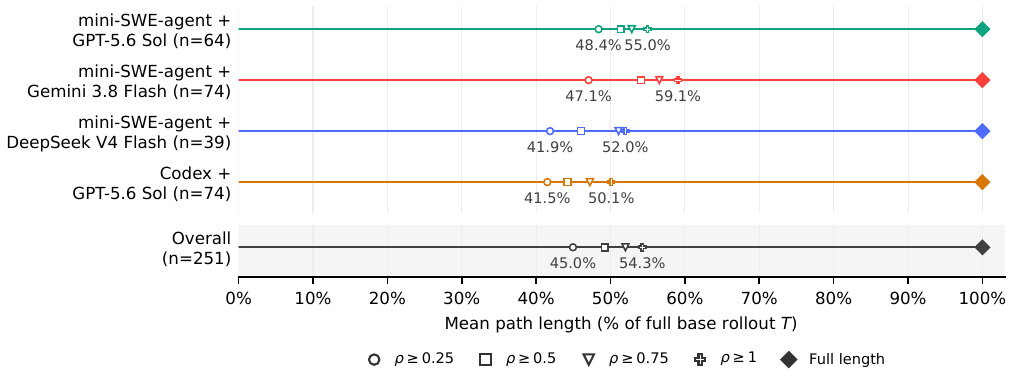}
    \caption{Resolving branch path lengths in the 251 resolved rollouts. Horizontal lines span the full base rollout from 0 to 100\%; $\filleddiamondmark$ marks its full length. $\opencirclemark$, $\Box$, $\triangledown$, and \openplusmark{} show the mean shortest resolving branch path lengths at reliability thresholds of $0.25$, $0.50$, $0.75$, and $1.00$, respectively. Branch lengths include both the base prefix and branch turns. Each length is expressed as a percentage of its rollout's $T$ before averaging.}\label{figure:position-by-model}
\end{figure*}

\begin{table}[t]
    \centering
    \small
    \setlength{\tabcolsep}{1.5pt}
    \begin{tabular}{@{}lrrr@{}}
        \hline
        Agent / Model           & Rollouts & \shortstack{$t_{\mathrm{branch}}$                 \\(turns)} & \shortstack{$t_{\mathrm{branch}}/T$\\(\%)} \\
        \hline
        mini-SWE-agent                                                                         \\
        \quad GPT-5.6 Sol       & 64       & $10.11\pm5.58$                    & $48.4\pm14.4$ \\
        \quad Gemini 3.8 Flash  & 74       & $76.81\pm54.71$                   & $47.1\pm25.9$ \\
        \quad DeepSeek V4 Flash & 39       & $38.03\pm30.31$                   & $41.9\pm25.6$ \\
        Codex                                                                                  \\
        \quad GPT-5.6 Sol       & 74       & $9.93\pm8.14$                     & $41.5\pm17.1$ \\
        Overall                 & 251      & $34.06\pm43.72$                   & $45.0\pm21.2$ \\
        \hline
    \end{tabular}
    \caption{Shortest resolving branch path lengths $t_{\mathrm{branch}}$ in the 251 resolved rollouts, as mean $\pm$ population standard deviation. The branch threshold requires at least one resolved branch per branch point. Path lengths include the base prefix and branch turns. Normalized lengths $t_{\mathrm{branch}}/T$ are expressed as percentages before averaging.}\label{table:successful-state-lengths}
\end{table}

\subsubsection{Shorter Paths under Higher Reliability Requirements}

We examine whether shorter resolving paths remain when multiple branches from the same branch point resolve the issue.
Requiring more resolved branches reduces reliance on a single successful sample.
A reliability threshold of $0.25$ requires at least one of the 4 sampled branches to resolve.
Thresholds of $0.50$, $0.75$, and $1.00$ require at least two, three, and four resolved branches, respectively.
For each threshold $q$, we compute $t_{\mathrm{branch}}$ with its condition replaced by $\rho(s_t)\geq q$.

All 251 resolved rollouts retain a resolving branch path shorter than $T$ even at a reliability threshold of $1.00$.
The mean normalized shortest resolving branch path length, $t_{\mathrm{branch}}/T$, increases from 45.0\% at a threshold of $0.25$ to 54.3\% at a threshold of $1.00$.
The existence of shorter resolving paths therefore does not rely on a single successful sample at a branch point.
Figure~\ref{figure:position-by-model} \mbox{shows all thresholds}.

The average difference from the first resolving base patch nearly disappears at a threshold of $1.00$.
The mean $t_{\mathrm{branch}}/T$ of 54.3\% is close to the mean $t_{\mathrm{base}}/T$ of 54.0\%.
For mini-SWE-agent with GPT-5.6 Sol, the mean $t_{\mathrm{branch}}/T$ exceeds the mean $t_{\mathrm{base}}/T$: 55.0\% versus 51.2\%.
Appendix~\ref{appendix:branch-path-lengths} gives the selection rule and numerical values.

\subsubsection{Reliability over Rollout Progress}\label{subsection:reliability-over-rollout-progress}

\begin{figure}[t]
    \centering
    \includegraphics[width=\columnwidth]{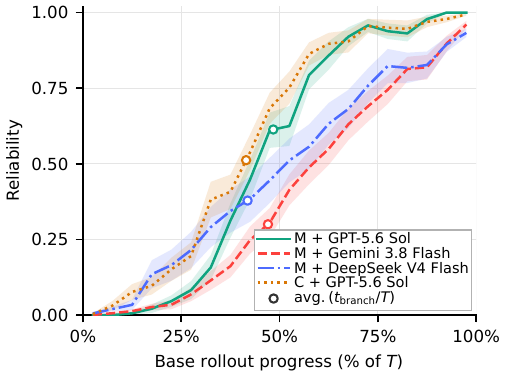}
    \caption{Mean reliability across 20 intervals of base rollout progress in the 251 resolved rollouts. States are averaged within each rollout, and then contributing rollouts receive equal weight. Shading shows $\pm1$ standard error across rollout means. Short rollouts can have no recorded state in an interval and are omitted there. The GPT-5.6 Sol agents therefore contribute 30--64 (M) and 40--74 (C) rollouts per interval; Gemini 3.8 Flash and DeepSeek V4 Flash contribute 74 and 39, respectively. M and C denote mini-SWE-agent and Codex.}\label{figure:reliability-by-position}
\end{figure}

Resolved branches become more common as base rollouts progress.
Mean reliability rises from 0.043 in the first quarter to 0.919 in the final quarter.
Figure~\ref{figure:reliability-by-position} shows the trend by agent.
This analysis includes branch points whose inherited patches already resolve the issue.
The increase therefore combines producing new resolving patches with preserving existing ones.

Individual rollouts can still lose reliability between adjacent states.
Across all adjacent-state pairs, 7.16\% show an increase and 5.24\% show a decrease.
The remaining pairs are unchanged.
With 4 branches per state, changes can reflect both sampling variation and changes in \mbox{the inherited state}.

The Promptfoo case illustrates how reliability reflects changes in the repository state caused by the base rollout.
In DeepSeek V4 Flash's rollout on Promptfoo-9313, a faulty \texttt{sed} command produces 18 copies of a declaration.
Reliability drops from 0.75 before the edit to 0 afterward.
This drop shows that reliability captures the increased difficulty of producing a resolving patch from the damaged state.
Appendix~\ref{appendix:case-promptfoo} documents the edit and subsequent recovery.

\subsubsection{Base Action After a Resolving Branch Appears}\label{subsection:remaining-turns}

\begin{figure*}[tp]
    \centering
    \includegraphics[width=\textwidth]{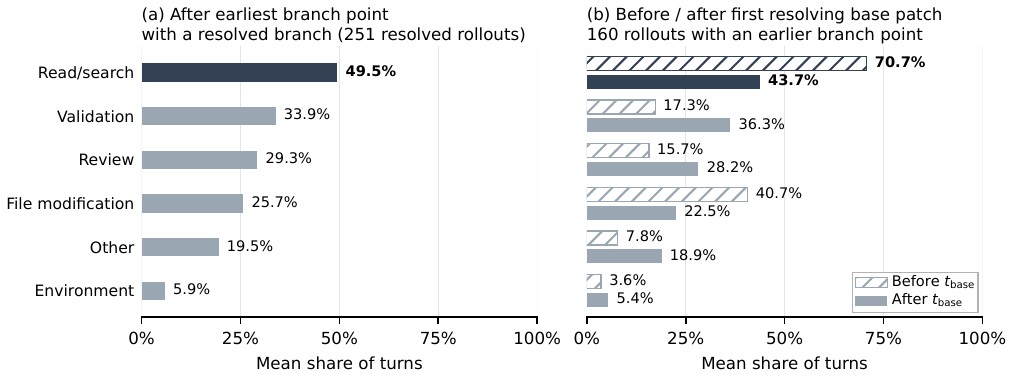}
    \caption{Base action after the earliest branch point with a resolved branch. (a) Mean shares of subsequent turns in all 251 resolved rollouts. (b) Shares before and after the first resolving base patch in the 160 rollouts whose branch point occurs earlier. The turn producing that patch belongs to the before interval. Rollouts receive equal weight, and action labels can overlap. Actions are ordered by descending share in (a).}\label{figure:activity-after-opportunity}
\end{figure*}

Read/search is the most common base action after the earliest branch point with a resolved branch.
Across the resolved rollouts, it appears in an average of 49.5\% of subsequent turns (Figure~\ref{figure:activity-after-opportunity}a).
For a branch point $s_t$, we analyze base turns $t+1,\ldots,T$; the turn that produced $s_t$ is excluded.
The labels describe tool operations and a turn can receive multiple labels, so the shares need not sum to one.
Codex is an exception: read/search (27.9\%), validation (29.2\%), and other (29.9\%) are similar.

To examine these actions in more detail, we divide the remaining base turns into two intervals at the first resolving base patch.
This comparison uses the 160 resolved rollouts whose earliest branch point with a resolved branch precedes the first resolving base patch: $t_{\mathrm{root}}<t_{\mathrm{base}}$.
Read/search accounts for a larger mean share of turns before the first resolving base patch (70.7\%) than afterward (43.7\%).
Validation and review become more common afterward (Figure~\ref{figure:activity-after-opportunity}b).
Appendix~\ref{appendix:activity-tagging} specifies the action labels, interval boundaries, and aggregation rules.

Case studies illustrate what the base agent does between the earliest branch point with a resolved branch and the first resolving base patch.
In DeepSeek V4 Flash's verl-6506 rollout, a branch from state $s_{11}$ resolves the issue in one turn.
However, the base agent expresses uncertainty about tensor dimensions in its reasoning.
It then rereads code and runs small experiments.
The base agent eventually produces its first resolving patch at turn~19.
Although the additional experiments provide useful evidence, the resolved branch shows that a resolving patch could be produced without them.

Repeated inspection and edit recovery also occupy this interval.
In Coral-1186, all four branches from state~27 resolve the issue.
At turn~27, the base agent states that it will implement the fix but only reads code.
It continues inspecting code through turn~30, then transforms text without saving it to the source at turn~31 and produces its first resolving patch at turn~32.
In Promptfoo-9313, the editing mistake described in Section~\ref{subsection:reliability-over-rollout-progress} requires backup restoration and file reconstruction.
The base rollout first resolves the issue at turn~39.
Appendices~\ref{appendix:case-verl}, \ref{appendix:case-coral}, and~\ref{appendix:case-promptfoo} describe these cases in more detail.

\subsection{Resolving Patches in Unresolved Rollouts}\label{subsection:research-question-2}

Of the 444 base rollouts, 193 terminate without a resolving patch.
This subsection analyzes these \mbox{193 unresolved rollouts}.

\subsubsection{Earlier Base Patches and Additional Branch Patches}\label{subsection:unrealized-repairs}

Unresolved rollouts conceal two kinds of resolving paths.
Among the unresolved rollouts, 13 previously contained a resolving base patch.
Later changes leave them unresolved at termination.
Short branching finds resolving patches in 19 additional rollouts whose base rollouts contain none.

All 32 of these unresolved rollouts (16.6\%) have a resolving branch path shorter than the full base rollout: $t_{\mathrm{branch}}<T$.
Their shortest resolving branch paths average 47.5\% of the full base rollout length, measured by $t_{\mathrm{branch}}/T$ (Table~\ref{table:failed-state-lengths}).
For the 13 rollouts with a resolving base patch, the mean $t_{\mathrm{base}}/T$ is 51.7\%.

Short branching enables a more detailed analysis of failed rollouts by identifying resolving paths that the base rollout never took.
It distinguishes rollouts that lost an existing resolving patch from those that never produced one despite having a resolving branch.
This distinction guides the following case studies of how these opportunities were lost.

\begin{table}[t]
    \centering
    \small
    \setlength{\tabcolsep}{1.5pt}
    \begin{tabular}{@{}lrrr@{}}
        \hline
        Agent / Model           & Rollouts & \shortstack{$t_{\mathrm{branch}}$                 \\(turns)} & \shortstack{$t_{\mathrm{branch}}/T$\\(\%)} \\
        \hline
        mini-SWE-agent                                                                         \\
        \quad GPT-5.6 Sol       & 5        & $12.20\pm2.79$                    & $42.3\pm9.5$  \\
        \quad Gemini 3.8 Flash  & 11       & $78.45\pm57.15$                   & $58.5\pm27.8$ \\
        \quad DeepSeek V4 Flash & 13       & $49.62\pm40.23$                   & $47.6\pm28.5$ \\
        Codex                                                                                  \\
        \quad GPT-5.6 Sol       & 3        & $5.33\pm0.94$                     & $15.2\pm1.5$  \\
        Overall                 & 32       & $49.53\pm49.70$                   & $47.5\pm27.4$ \\
        \hline
    \end{tabular}
    \caption{Resolving path lengths within unresolved rollouts, as mean $\pm$ population standard deviation. Each row includes only the $n$ rollouts with a resolved branch. In the pooled results, branch lengths describe 32 rollouts. Branch path lengths include branch turns.}\label{table:failed-state-lengths}
\end{table}

\subsubsection{Resolved Branches Occur at Few Branch Points with Lower Reliability}

Resolved branches are observed at few branch points in unresolved rollouts.
Among the 32 rollouts with a resolved branch, the mean share of branch points with $\rho>0$ is 10.1\%, with a median of 4.3\%.
In 9 rollouts, only one branch point has a resolved branch.
Pooling all recorded states across all 193 unresolved rollouts, 98.5\% have \mbox{no resolved branch}.

\begin{figure}[!t]
    \centering
    \includegraphics[width=\columnwidth]{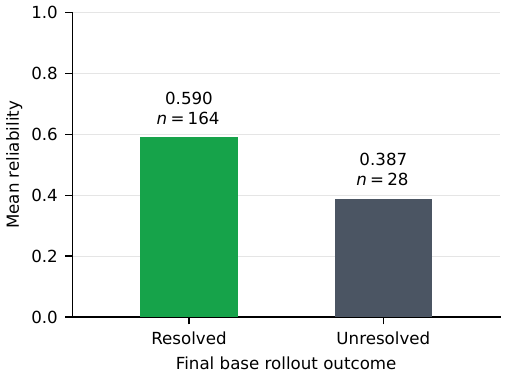}
    \caption{Mean reliability by final base rollout outcome. Only branch points with an unresolved base patch and at least one resolved branch are included. Reliability is averaged within each rollout, then across rollouts with equal weight. $n$ denotes the number of rollouts with qualifying branch points.}\label{figure:branch-reliability-by-outcome}
\end{figure}

At branch points with an unresolved base patch and at least one resolved branch, reliability is lower in rollouts that ultimately remain unresolved.
Mean reliability is 0.387 across 28 unresolved rollouts, compared with 0.590 across 164 \mbox{resolved rollouts (Figure~\ref{figure:branch-reliability-by-outcome})}.

\subsubsection{Continued Action and Incomplete Local Validation}\label{subsection:lost-main-success}

\begin{figure*}[t]
    \centering
    \includegraphics[width=\textwidth]{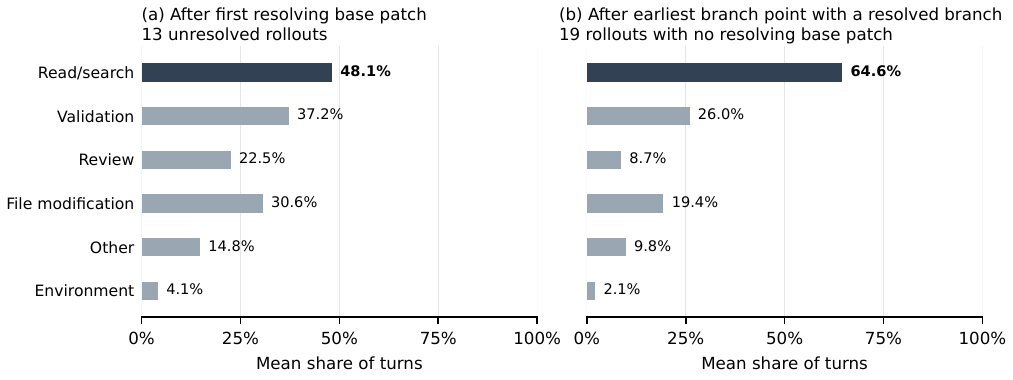}
    \caption{Base actions in two disjoint groups of unresolved rollouts, pooled across all four agents. (a) Turns after the first resolving base patch in 13 rollouts. (b) Turns after the earliest branch point with a resolved branch in 19 rollouts that never have a resolving base patch. Bars show mean within-rollout shares through termination, with equal weight per rollout. Starting turns are excluded, and labels can overlap. Action order matches Figure~\ref{figure:activity-after-opportunity}a.}\label{figure:failed-rollout-activity}
\end{figure*}

To understand how these resolving opportunities are lost, we examine the subsequent base actions in the two groups of unresolved rollouts.
The 13 rollouts with an earlier resolving base patch continue for an average of 42 turns after that patch.
Read/search appears in 48.1\% of subsequent turns on average.
For the 19 rollouts with resolving patches only in branches, read/search appears in 64.6\% of turns after the earliest branch point with a resolved branch.
Figure~\ref{figure:failed-rollout-activity} shows the action distributions for these two groups.

\begin{table*}[t]
    \centering
    \small
    \setlength{\tabcolsep}{6pt}
    \begin{tabular}{@{}lrrrrr@{}}
        \hline
                                & \multicolumn{3}{c}{Per branch} & \multicolumn{2}{c}{Per base turn}                                                \\
        Agent / Model           & Turns                          & Input tokens                      & Output tokens & Input tokens & Output tokens \\
        \hline
        mini-SWE-agent                                                                                                                              \\
        \quad GPT-5.6 Sol       & 1.39                           & 55,373                            & 560           & 39,032       & 483           \\
        \quad Gemini 3.8 Flash  & 2.05                           & 210,171                           & 1,149         & 116,444      & 581           \\
        \quad DeepSeek V4 Flash & 1.61                           & 100,705                           & 1,222         & 63,927       & 325           \\
        Codex                                                                                                                                       \\
        \quad GPT-5.6 Sol       & 1.15                           & 49,575                            & 453           & 48,615       & 285           \\
        Overall                 & 1.78                           & 149,194                           & 1,071         & 87,709       & 465           \\
        \hline
    \end{tabular}
    \caption{Mean recorded turns and token use across all 444 base rollouts and their branches. Per-branch values count the full branch continuation, including unresolved branches. Per-base-turn values count one recorded base response and its tool results. Input tokens include the history supplied to each model call.}\label{table:branch-cost}
\end{table*}

Continued revision can introduce mistakes after a resolving base patch has been produced.
In GPT-5.6 Sol's Ironclaw-3735 rollout with mini-SWE-agent, removing an adapter at turn~16 leaves stale field references.
The agent repairs them at turn~17, but a validation change at turn~21 returns \texttt{Blank} where the verifier expects \texttt{InvalidId}.
This change leaves the patch unresolved through termination.
Appendix~\ref{appendix:case-ironclaw} separates this terminal regression from the recovered field error; the agent's stated compatibility and validation goals do not establish unnecessary hesitation as their cause.

Uncertainty and repeated inspection also occur in rollouts with resolving patches only in branches.
In DeepSeek V4 Flash's Lexical-8676 rollout, a branch from state~54 resolves the issue, but the next base turn expresses uncertainty about whether to break or return from the decorator-handling path and rereads that code.
In its MikroORM-7799 rollout, the base agent repeatedly announces an edit but continues reading; the turn~57 read repeats a subset of code already read at turn~54.
Both base rollouts remain unresolved throughout.
Appendices~\ref{appendix:case-lexical} and~\ref{appendix:case-mikroorm} document the reasoning, commands, and resolving branch patches, while distinguishing these behaviors from demonstrated causes of final failure.

In rollouts with resolving patches only in branches, the base agent can miss the solution by narrowing both its patch and its tests to part of the requirement.
In DeepSeek V4 Flash's MikroORM-7799 rollout, a branch resolves the snapshot-metadata issue using the existing full-snapshot path.
The base agent instead patches column comments, and its self-authored test checks only a single column's comment.
Its local tests pass, but no base patch resolves the issue.

Another mistake is encoding the same incorrect requirement in both the implementation and its tests.
In DeepSeek V4 Flash's Hermes Desktop-249 rollout, the base patch excludes quotes from YAML source spans that should include them.
Its tests accept this behavior, and the rollout terminates unresolved.
A resolving branch returns spans that include the quotes.
Appendices~\ref{appendix:case-mikroorm} and~\ref{appendix:case-hermes} describe these cases in more detail.

\subsection{Execution Cost and Limitations of Short Branching}\label{subsection:research-question-3}

We examine the cost of short branching and the resolving paths its constraints may leave unexplored.

\paragraph{Execution Cost.}

Short branches are brief individually, but probing every branch point requires additional model calls.
A branch averages 1.78 recorded turns.
Counting input and output together, a full branch uses 1.70 times as many recorded tokens as one base turn (Table~\ref{table:branch-cost}).
We sample 4 branches at every branch point.
The complete analysis therefore executes 136,220 branches across 444 base rollouts.
Appendix~\ref{appendix:recorded-cost} details token accounting and aggregate costs, and Appendix~\ref{appendix:computational-resources} describes \mbox{the experimental infrastructure}.

\paragraph{Limitations.}

Stopping after the first completed file operation can prevent a branch from finishing its intended change.
In DeepSeek V4 Flash's DeepAgents-3866 rollout, the fix must prevent executor cleanup from blocking a timed call.
Some branches stop after declaring an executor without connecting it to the call; another stops after writing only a reproducer.
These incomplete patches show how short branching can miss resolving paths that require multiple completed edits.
Appendix~\ref{appendix:case-deepagents} shows the corresponding patches.

\section{Conclusion}\label{section:conclusion}

Short branching reveals opportunities to improve the efficiency of software engineering agents and enables a more detailed and systematic analysis of how they miss opportunities to resolve an issue.

All 251 resolved rollouts have a resolving branch path shorter than the full base rollout.
The shortest resolving branch paths average 45.0\% of the full base rollout length.
In 54.6\% of resolved rollouts, these paths are also shorter than the path to the first resolving base patch.
These results show that the agents could produce resolving patches in fewer turns than their recorded executions.
We categorize the additional work in resolved rollouts into uncertainty-driven exploration, repeated inspection before editing, and recovery from editing mistakes.

Comparing base and branch patches distinguishes two ways in which unresolved rollouts miss resolving opportunities.
Among the 193 unresolved rollouts, 13 lose a resolving base patch, while short branching finds resolving patches in 19 additional rollouts whose base rollouts never produce one.
This distinction guides the analysis of subsequent base actions.
In unresolved rollouts, our case studies examine mistakes introduced by continued revision, fixes and tests that cover only part of the requirement, and tests that reinforce an incorrect interpretation of the requirement.

\section*{Limitations}

\textbf{We did not evaluate an online policy using short branching or actual execution cost savings.}
Short branching is a retrospective analysis method and does not implement a policy for deciding when to branch, which patch to select, or when to terminate the base rollout.
The reported lengths of the shortest resolving branch paths are obtained by retrospectively selecting among observed resolved branches.
These lengths include the turns executed along the selected paths, but exclude the full cost of executing and evaluating multiple branches to discover and select those paths.

\textbf{Measured reliability and the lengths of the shortest resolving branch paths depend on a finite sample of branches.}
We generate 4 branches from each state with a budget of at most 4 turns per branch and measure reliability as the fraction that resolve the issue.
Zero resolved branches do not establish that no resolving path exists from that state, while all 4 branches resolving the issue does not establish that the true resolution probability is one.
Finite sampling may miss an earlier branch point with a resolved branch or a shorter \mbox{resolving branch path}.

\textbf{Short branching may miss resolving paths that require further exploration or multiple edits.}
Branches cannot perform additional inspection or testing and terminate immediately after the first \texttt{edit} or \texttt{write} operation completes without error, so an implementation may remain incomplete if the model intended to make changes \mbox{over multiple turns}.

\textbf{Passing the benchmark does not guarantee complete satisfaction of the issue requirements or code quality.}
In this study, issue resolution is determined by the issue-specific benchmark verifier.
Even after a patch passes the verifier, other defects may remain or maintainability may be inadequate, so further testing and review can remain valuable after the first resolving patch.
Our comparisons therefore do not establish that all subsequent base-rollout actions are unnecessary.

\textbf{We did not evaluate generalization to other experimental conditions or the stability of results across repeated runs.}
Our experiments covered 111 issues from one SWE-rebench snapshot and 4 agents built on 3 backbone models, with one base rollout for each combination of issue and agent.
We have not verified whether the same results hold for other issue distributions, models, or agent scaffolds.
Furthermore, results conditioned on resolved base rollouts, including normalized path lengths and reliability trends, apply only to that cohort.

\section*{Ethical Considerations}

Our study is intended to support retrospective diagnosis of software-engineering agent rollouts.
Using early resolvability to justify premature termination or reduced validation could allow undetected defects and vulnerabilities to persist in deployed software.
Deployment decisions should therefore include issue-appropriate testing and human review.
Short branching also consumes computational resources through additional model inference and benchmark evaluation.
Our measurements do not establish reductions in total energy use \mbox{or environmental impact}.

\section*{Acknowledgments}

This work was supported by Institute of Information \& communications Technology Planning \& Evaluation (IITP) and the National Research Foundation of Korea (NRF) grant, funded by the Korea government (MSIT) (RS-2019-II191906, Artificial Intelligence Graduate School Program (POSTECH) (5\%); RS-2024-00457882, National AI Research Lab Project (10\%); No. RS-2024-00509258 and No. RS-2024-00469482, Global AI Frontier Lab (40\%); RS-2025-00560062 (30\%); RS-2026-25531812, Safety Shielding (10\%); RS-2026-25616313, Star Fellowship (5\%)).

\bibliography{custom}

\appendix

\section{Runtime Environment}\label{appendix:computational-resources}

\subsection{Language Models}

Table~\ref{table:rollout-length} lists settings and base rollout lengths.
Codex uses GPT-5.6 Sol with the same settings as mini-SWE-agent.

\paragraph{GPT-5.6 Sol.}
We use the OpenAI API with medium reasoning effort, the documented API default~\citep{openai2026gpt56api}.
The model's parameter count is not publicly reported~\citep{openai2026gpt56}.

\paragraph{Gemini 3.8 Flash.}
We use the API provided through Google AI Studio with medium reasoning effort, the documented Gemini API default~\citep{google2026gemini38api}.
The model's parameter count is not publicly reported~\citep{googledeepmind2026gemini38flash}.

\paragraph{DeepSeek V4 Flash.}
We access StreamLake's FP8 model through the OpenRouter API with high reasoning effort, matching the default documented by DeepSeek~\citep{deepseek2026thinkingmode}.
DeepSeek V4 Flash is a mixture-of-experts model with 284 billion total parameters and 13 billion activated parameters per token~\citep{deepseekai2026deepseekv4}.

\subsection{Agent and Verification Environment}

Each rollout and its evaluations run in the same Docker container.
Each container is allocated one CPU, 4,096\,MB of memory, and 10,240\,MB of storage.
The host has an AMD Ryzen Threadripper PRO 5975WX processor with 32 cores and 256\,\mbox{GB of RAM\@}.

\subsection{Software}

Table~\ref{table:runtime-software} lists the software versions.

\begin{table}[t]
    \centering
    \small
    \begin{tabular}{@{}lr@{}}
        \hline
        Software                                                             & Version \\
        \hline
        Python                                                               & 3.14    \\
        Docker Engine                                                        & 29.7.2  \\
        \href{https://pypi.org/project/harbor/}{\texttt{harbor}}             & 0.23.0  \\
        \href{https://pypi.org/project/langchain/}{\texttt{langchain}}       & 1.4.0   \\
        \href{https://pypi.org/project/openai/}{\texttt{openai}}             & 2.54.0  \\
        \href{https://pypi.org/project/google-genai/}{\texttt{google-genai}} & 2.24.0  \\
        \href{https://pypi.org/project/openrouter/}{\texttt{openrouter}}     & 0.10.8  \\
        \href{https://pypi.org/project/bashlex/}{\texttt{bashlex}}           & 0.18    \\
        \hline
    \end{tabular}
    \caption{Software versions. Python package names link to their official PyPI pages; package versions follow the archived dependency lock. The Docker Engine version was checked on the connected host on October 12, 2026.}\label{table:runtime-software}
\end{table}

\section{Base Rollouts}\label{appendix:base-rollouts}

\subsection{Statistics}

We use \texttt{SWE-rebench-07-2026}, a curated SWE-rebench subset~\citep{badertdinov2026swerebenchv2} distributed through Harbor Hub\footnote{Dataset identifier: \texttt{ibragim-badertdinov/}\allowbreak\texttt{swe-rebench-07-2026}.}, containing 111 challenging issues across five programming languages from the July 2026 leaderboard snapshot.
We run mini-SWE-agent with GPT-5.6 Sol, Gemini 3.8 Flash, and DeepSeek V4 Flash, and Codex with GPT-5.6 Sol, once each on these issues.
The 444 base rollouts contain 34,055 recorded states, and 251 rollouts terminate with a resolving patch.

\subsection{Implementation and Recorded Turns}

We reimplement the \texttt{mini-swe-agent} interaction loop~\citep{yang2024sweagent} in LangChain, including its prompts, tool schema, and fallback handling for failed tool calls.
Each base rollout has a budget of 250 recorded turns.
The model receives a \texttt{bash} tool for repository inspection, editing, and testing, with automatic tool selection.
An unknown tool or a missing command argument produces an error message in the history for the next turn.
A nonzero shell exit status is returned to the model as \mbox{a tool result}.

Codex runs as the Codex CLI~\citep{openai2025codex}, version 0.169.0, with its native instructions and its \texttt{exec\_command}, \texttt{write\_stdin}, and \texttt{apply\_patch} tools.
We disable approvals, user-input requests, subagents, web search, and Code Mode, and stop a rollout if Codex compacts its history.
We pause Codex after each model response and its tool results to sample branches, so its turns and budget are counted as for mini-SWE-agent.

A turn consists of one model response and its associated tool results; multiple tool calls in one response still count as one turn.
A base response without tool calls ends the rollout and is not recorded.
A branch response without tool calls is recorded and ends the branch; the resulting final patch is evaluated.
State $s_t$ is the state after $t$ recorded turns, with initial state $s_0$ and terminal base state $s_T$.
We write $\Delta_t$ for the patch at $s_t$ relative to the initial repository and $\Delta_T$ for the final base patch.

\subsection{State Evaluation}

We evaluate each recorded state using the Harbor framework's issue-specific verifier.
Evaluation errors are recorded separately and assigned reward zero during aggregation.
In 119 base verifications, neither \texttt{reward.txt} nor \texttt{reward.json} was found.

A resolving base state reached at turn $t$ has path length $t$.
To compare rollouts of different lengths, we divide each path length by its rollout's $T$ and express the result as a percentage before averaging with equal weight per rollout.

\section{Short Branches}\label{appendix:short-branches}

\subsection{Statistics and Cost}\label{appendix:recorded-cost}

We generate 4 short branches at every recorded state of each base rollout, obtaining 136,220 short branches.
A branch averages 1.78 recorded turns and uses 1.70 times as many input and output tokens combined as one base turn.
Table~\ref{table:recorded-token-totals} reports total token usage across the base rollouts and all short branches.
We count each recorded base turn once and sum only newly executed branch turns, excluding copied base-prefix records.
Input and output token counts are available for every recorded base turn and branch turn, so no recorded turn is omitted from these totals.
Input tokens include the inherited history supplied to each model call.
Output tokens already include reported reasoning tokens.
Responses discarded or regenerated before recording, unrecorded retries, and benchmark evaluation are outside this accounting.

\begin{table}[ht]
    \centering
    \small
    \setlength{\tabcolsep}{4pt}
    \begin{tabular}{@{}lrr@{}}
        \hline
        Agent / Model           & Input (M)  & Output (M) \\
        \hline
        mini-SWE-agent                                    \\
        \quad GPT-5.6 Sol       & 673.717    & 7.046      \\
        \quad Gemini 3.8 Flash  & 16,716.245 & 90.405     \\
        \quad DeepSeek V4 Flash & 5,228.037  & 58.373     \\
        Codex                                             \\
        \quad GPT-5.6 Sol       & 692.102    & 5.876      \\
        Overall                 & 23,310.102 & 161.700    \\
        \hline
    \end{tabular}
    \caption{Total input and output tokens for base rollouts and short branches. M denotes one million tokens.}\label{table:recorded-token-totals}
\end{table}

\subsection{Implementation and Fallback Policy}

Branches use a custom harness with OpenCode-style \texttt{edit} and \texttt{write} tools.
For a short-branch API call, we retain the existing messages, replace the tool specifications with only \texttt{edit} and \texttt{write}, and require a tool call through the \texttt{required} option.
A short branch ends immediately after the first \texttt{edit} or \texttt{write} operation completes without error, or when its turn budget is exhausted.
The 4-turn budget therefore provides opportunities to recover from file-operation errors; it does not permit \mbox{4 completed edits}.

Edit-execution errors are appended to the branch history and can inform the next recorded turn.
A shared per-branch retry allowance of eight, separate from the recorded-turn budget, handles malformed arguments, unavailable tool calls, and verifier timeouts.
Malformed or unavailable calls are regenerated from the same history before a turn is recorded.
A verifier timeout restores the branch checkpoint and regenerates the branch.

\subsection{Environment Checkpointing}

Before short branching, we checkpoint the working repository with Git.
We execute the short branch and restore the repository to that checkpoint afterward.
Branch edits and messages do not alter \mbox{the base rollout}.

\subsection{State Evaluation and Reliability}

For each branch $i$ from $s_t$, we evaluate its final patch $\Delta'_{t,i}$ using the Harbor framework's issue-specific verifier.
This patch is the repository diff at branch termination relative to the initial repository.
The branch outcome is $y_{t,i}=f(x,\Delta'_{t,i})$, and the branch is resolved if $y_{t,i}=1$.
Verifier results are saved for analysis and are not returned to either the base or branch policy.
Evaluation errors are recorded separately and assigned reward zero during aggregation.
The retained records identify 275 distinct failures originating in branch verifications in which neither \texttt{reward.txt} nor \texttt{reward.json} was available, excluding duplicate records and reused base verification failures.

The reliability $\rho_{4,4}(s_t)$ is the fraction of the 4 sampled branches whose final patches pass the verifier under the 4-turn budget.
It includes branches that preserve an inherited resolving patch.

\paragraph{Reliability over rollout progress.}
We use the recorded states of the 251 base rollouts that terminate resolved and divide relative progress $t/T$ into 20 equal intervals.
We first average reliability within each rollout and interval, then give contributing rollouts equal weight.
A rollout with no state in an interval is omitted there rather than assigned zero, so the number of contributing rollouts can vary across intervals.
The shading in Figure~\ref{figure:reliability-by-position} shows $\pm1$ standard error across rollout means, computed as the sample standard deviation divided by the square root of the number \mbox{of contributing rollouts}.

Fractions of increasing, decreasing, and unchanged reliability instead give equal weight to each originally adjacent state pair.
Longer rollouts therefore contribute more pairs to this calculation.

\subsection{Resolving Path Lengths}\label{appendix:branch-path-lengths}

For a branch point $s_t$ with $\rho(s_t)>0$, $j(s_t)\leq B$ is the total number of turns executed by the shortest resolved branch from $s_t$, whose final patch passes the verifier.
Its path length is $t+j(s_t)$, including all branch turns spent retrying failed file operations before termination.
The branch point position $t$ excludes those branch turns.
We normalize branch path lengths by the corresponding base rollout's $T$ before averaging, as \mbox{for base paths}.

For each reliability threshold $q$, we first retain branch points satisfying $\rho_{4,4}(s_t)\ge q$ and then select the shortest path to a final resolving branch state from any of those points.
The search includes all qualifying branch points, not only the earliest one.
All 251 resolved base rollouts have a qualifying path at every threshold.
Table~\ref{table:reliability-threshold-path-lengths} reports the mean normalized path lengths.

\begin{table}[ht]
    \centering
    \small
    \setlength{\tabcolsep}{3pt}
    \begin{tabular}{@{}lrrrr@{}}
        \hline
                                & \multicolumn{4}{c}{Reliability threshold $q$}                            \\
        Agent / Model           & $0.25$                                        & $0.50$ & $0.75$ & $1.00$ \\
        \hline
        mini-SWE-agent                                                                                     \\
        \quad GPT-5.6 Sol       & 48.4                                          & 51.4   & 52.9   & 55.0   \\
        \quad Gemini 3.8 Flash  & 47.1                                          & 54.1   & 56.6   & 59.1   \\
        \quad DeepSeek V4 Flash & 41.9                                          & 46.0   & 51.1   & 52.0   \\
        Codex                                                                                              \\
        \quad GPT-5.6 Sol       & 41.5                                          & 44.2   & 47.2   & 50.1   \\
        Overall                 & 45.0                                          & 49.2   & 52.0   & 54.3   \\
        \hline
    \end{tabular}
    \caption{Mean shortest resolving branch path length (\% of $T$) after filtering branch points by reliability, over the 251 resolved base rollouts.}\label{table:reliability-threshold-path-lengths}
\end{table}

\section{Actions}\label{appendix:activity-tagging}

\subsection{Tagging Categories and Criteria}

We tag agent tool calls as \texttt{inspect}, \texttt{edit}, \texttt{validate}, \texttt{review}, \texttt{environment}, or \texttt{other}, as defined in Table~\ref{table:activity-taxonomy}.
The action labels are assigned by rule-based classification of parsed commands.
An agent action can contain multiple tool calls, and a Bash tool call can chain multiple commands or execute inline code.
For Codex, \texttt{exec\_command} calls are classified as Bash tool calls, \texttt{apply\_patch} is tagged as \texttt{edit}, and \texttt{write\_stdin} is tagged as \texttt{other}.
A single agent action can therefore receive multiple action labels.
We take the union of its tool-call labels, counting each action label at most once per turn.

\begin{table*}[t]
    \centering
    \begin{tabular}{@{}p{0.16\textwidth}p{0.34\textwidth}p{0.43\textwidth}@{}}
        \hline
        \raggedright Category             & \raggedright Operational criterion                                                                                                            & \raggedright Representative examples and boundaries                                                                                                                                                                \tabularnewline
        \hline
        \raggedright \texttt{inspect}     & \raggedright Recognized file reads, searches, listings, and content inspection.                                                               & \raggedright \texttt{cat file}, \texttt{rg pattern}, \texttt{git grep}, and direct inline file reads. Reading test source is inspection, not validation.                                                           \tabularnewline
        \raggedright \texttt{edit}        & \raggedright Recognized file writes, replacements, deletions, or working-tree changes.                                                        & \raggedright \texttt{edit}, \texttt{write}, \texttt{sed -i}, \texttt{git restore}, and output redirected to a file. Writing a test is editing; it does not establish that the test ran.                            \tabularnewline
        \raggedright \texttt{validate}    & \raggedright Recognized test, build, compilation, lint, type-check, or assertion operations.                                                  & \raggedright \texttt{pytest}, \texttt{cargo test}, \texttt{tsc}, and direct inline assertions. A formatter in check mode is validation; a formatter that writes files is editing.                                  \tabularnewline
        \raggedright \texttt{review}      & \raggedright Recognized inspection of changes, revision history, or version-control status.                                                   & \raggedright \texttt{git diff}, \texttt{git status}, \texttt{git log}, and \texttt{git blame}. Searching tracked content with \texttt{git grep} is inspection.                                                     \tabularnewline
        \raggedright \texttt{environment} & \raggedright Recognized dependency, configuration, process, or environment-management operations.                                             & \raggedright \texttt{pip install}, \texttt{npm install}, \texttt{mkdir}, \texttt{export}, and \texttt{git config}. Recognized wrapped commands retain their operation; for example, \texttt{uv run pytest} is validation. \tabularnewline
        \raggedright \texttt{other}       & \raggedright Operations whose action category cannot be identified by the supported rules, or calls containing only neutral shell operations. & \raggedright Unknown executables, named scripts whose contents are unavailable to the classifier, unsupported syntax, and standalone completion messages. This label can coexist with a recognized operation.      \tabularnewline
        \hline
    \end{tabular}
    \caption{Action categories and rule-based tagging criteria.}\label{table:activity-taxonomy}
\end{table*}

\subsection{Parsing Rules and Examples}

\paragraph{Shell commands and strings.}
We use \texttt{bashlex} to distinguish commands from quoted strings.
For example, \texttt{echo 'pytest'} is tagged as \texttt{other}, whereas \texttt{pytest} is tagged as \texttt{validate}.

\paragraph{Compound shell commands.}
We use \texttt{bashlex} to parse chained commands and combine their action labels.
For example, \texttt{cat source.py \&\& pytest} receives both \texttt{inspect} and \texttt{validate}.
Because this is static analysis, these labels do not establish whether the second command executes.

\paragraph{Redirections.}
Redirecting output to an ordinary file adds the \texttt{edit} action label.
For example, \texttt{pytest > result.log} receives both \texttt{validate} and \texttt{edit}.
Redirection to \texttt{/dev/null}, \texttt{/dev/stdout}, or \texttt{/dev/stderr} does not add \texttt{edit}.

\paragraph{Sed commands.}
A \texttt{sed} command with an in-place option is tagged as \texttt{edit}; otherwise, it is tagged as \texttt{inspect}.
A separate file-output redirection can additionally produce an \texttt{edit} action label.

\paragraph{Inline code.}
We statically parse inline Python and JavaScript to identify supported operations.
For example, a direct \texttt{Path.read\_text(...)} call with a resolved binding is tagged as \texttt{inspect}.
The same expression appearing only inside a code string is not treated as a file read.

\subsection{Action Intervals and Aggregation}\label{appendix:activity-aggregation}

Action shares measure recorded base turns, excluding branch execution turns.
For each rollout and nonempty analysis interval, we calculate the fraction of turns carrying each action label, then average these shares with equal weight per contributing rollout.
Intervals after a starting state exclude the turn that produced that state and include the ending turn.
In the before/after comparison, the before interval runs from just after the earliest branch point with a resolved branch through the first resolving base turn; the after interval contains the remaining base turns through termination.
The turn producing the first resolving base patch therefore belongs to the before interval.

\section{Representative Cases}\label{appendix:behavioral-cases}

The cases distinguish resolved base rollouts, unresolved rollouts that lose an earlier resolving patch, and unresolved rollouts with resolving patches only in branches.
Verl and Coral belong to the resolved group; Ironclaw belongs to the group that loses an earlier resolving patch.
Lexical and MikroORM provide uncertainty and unnecessary-hesitation examples, respectively, from the group whose base patches never resolve the issue.
All cases are mini-SWE-agent rollouts.
Behavioral interpretations below use recorded model text and subsequent actions; the existence of a resolving branch alone does not establish why the base rollout fails.

\begin{table*}[t]
    \centering
    \small
    \setlength{\tabcolsep}{3pt}
    \begin{tabular}{@{}p{0.40\textwidth}p{0.14\textwidth}p{0.11\textwidth}p{0.20\textwidth}p{0.04\textwidth}@{}}
        \hline
        \raggedright Harbor Hub task name (ref)                                                                        & \raggedright Model             & \raggedright Earliest branch point & \raggedright Inspected states / branches & \raggedright $T$ \tabularnewline
        \hline
        \raggedright \texttt{ibragim-badertdinov/}\allowbreak\texttt{fallow-rs\_\_\allowbreak{}fallow-913} (2)         & \raggedright GPT-5.6 Sol       & \raggedright 9                     & \raggedright 8--9 / 1--4                 & \raggedright 18 \tabularnewline
        \raggedright \texttt{ibragim-badertdinov/}\allowbreak\texttt{better-auth\_\_\allowbreak{}better-auth-9756} (3) & \raggedright GPT-5.6 Sol       & \raggedright 3                     & \raggedright 3 / 1--4                    & \raggedright 13 \tabularnewline
        \raggedright \texttt{ibragim-badertdinov/}\allowbreak\texttt{langchain-ai\_\_\allowbreak{}deepagents-3866} (2) & \raggedright DeepSeek V4 Flash & \raggedright 5                     & \raggedright 5--9 / 1--4                 & \raggedright 21 \tabularnewline
        \raggedright \texttt{ibragim-badertdinov/}\allowbreak\texttt{verl-project\_\_\allowbreak{}verl-6506} (2)       & \raggedright DeepSeek V4 Flash & \raggedright 9                     & \raggedright 11 / 1--4                   & \raggedright 29 \tabularnewline
        \raggedright \texttt{ibragim-badertdinov/}\allowbreak\texttt{withcoral\_\_\allowbreak{}coral-1186} (2)         & \raggedright DeepSeek V4 Flash & \raggedright 3                     & \raggedright 27 / 1--4                   & \raggedright 155 \tabularnewline
        \raggedright \texttt{ibragim-badertdinov/}\allowbreak\texttt{promptfoo\_\_\allowbreak{}promptfoo-9313} (2)     & \raggedright DeepSeek V4 Flash & \raggedright 7                     & \raggedright 30--31 / 1--4               & \raggedright 131 \tabularnewline
        \raggedright \texttt{ibragim-badertdinov/}\allowbreak\texttt{nearai\_\_\allowbreak{}ironclaw-3735} (2)         & \raggedright GPT-5.6 Sol       & \raggedright 11                    & \raggedright 11 / 1--4                   & \raggedright 26 \tabularnewline
        \raggedright \texttt{ibragim-badertdinov/}\allowbreak\texttt{facebook\_\_\allowbreak{}lexical-8676} (2)        & \raggedright DeepSeek V4 Flash & \raggedright 54                    & \raggedright 54 / 1                      & \raggedright 83 \tabularnewline
        \raggedright \texttt{ibragim-badertdinov/}\allowbreak\texttt{mikro-orm\_\_\allowbreak{}mikro-orm-7799} (2)     & \raggedright DeepSeek V4 Flash & \raggedright 12                    & \raggedright 12 / 1; 48 / 4              & \raggedright 90 \tabularnewline
        \raggedright \texttt{ibragim-badertdinov/}\allowbreak\texttt{fathah\_\_\allowbreak{}hermes-desktop-249} (2)    & \raggedright DeepSeek V4 Flash & \raggedright 4                     & \raggedright 4 / 1                       & \raggedright 44 \tabularnewline
        \hline
    \end{tabular}
    \caption{Representative cases identified by their official Harbor Hub task names. Parentheses give the refs. State numbers count completed base turns; the earliest branch point is the first with a resolved branch.}\label{table:behavioral-case-locations}
\end{table*}

\subsection{Fallow: Reproducing the Final Patch Before Termination}\label{appendix:case-fallow}

\texttt{ibragim-badertdinov/}\allowbreak\texttt{fallow-rs\_\_\allowbreak{}fallow-913} incorrectly reports service members as unused when an Angular external template references a component property initialized by an untyped \texttt{inject()} call.
The patch must recover this service binding while preserving the behavior of existing bindings.

In the GPT-5.6 Sol base rollout, no branch from state~8 resolves the issue, whereas all four from state~9 do.
State~9 is the earliest branch point with a resolved branch.
The base rollout first resolves the issue at turn~10 and terminates resolved at $T=18$.

At turn~9, the base rollout adds a stateful extractor and updates its callers.
A broad replacement also changes its call to the existing helper into a recursive self-call.
The compiler reports unconditional recursion.
The base rollout restores the qualified helper call at turn~10.

All four branches from state~9 replace the recursive call with the qualified helper call and resolve the issue after one branch turn, for a path length of $10$.
Each final branch diff is byte-identical to the final \mbox{base patch $\Delta_T$}.

The nonempty diff contains 4,222 characters.
This demonstrates reproduction of the final recorded patch before termination.
The shortest resolving path lengths are equal: $t_{\mathrm{branch}}=t_{\mathrm{base}}=10$.
The branches reproduce the final patch before the base rollout terminates, but do not reach a resolving patch in fewer turns than the base rollout's first resolution.

\subsection{Better Auth: Shared Statements and Converter Behavior}\label{appendix:patch-correspondence}

\texttt{ibragim-badertdinov/}\allowbreak\texttt{better-auth\_\_\allowbreak{}better-auth-9756} concerns a Drizzle adapter returning AND and OR condition groups separately while callers consume only the first element.
The converter must preserve both groups and handle single-group and empty conditions.

In the GPT-5.6 Sol base rollout, state~3 is the earliest branch point with a resolved branch; three of its four branches resolve the issue.
The base rollout first resolves the issue at turn~9 and terminates resolved at $T=13$.

Turn~4 identifies the need to combine the groups.
Following a repository instruction to create a failing test, the base rollout constructs SQL-rendering checks for two relational query methods.
They fail at turn~8; the source edit follows at turn~9.
The final patch adds 65 test lines, including imports.

Branches~2 and~4 resolve the issue after one turn.
Their two production statements match the final base rollout statements when indentation is ignored.
Branch~3 resolves the issue after two turns, its first containing no-op edit attempts.
It applies \texttt{and(...clause)} to nonempty groups; the base rollout uses \texttt{and(andClause, orClause)}.

The installed Drizzle combinators ignore undefined inputs and return undefined for an empty argument list.\footnote{Versioned implementation: \url{https://github.com/drizzle-team/drizzle-orm/blob/0.45.2/drizzle-orm/src/sql/expressions/conditions.ts}.}
Both constructions return one complete expression for mixed or single-group conditions and an empty array for no conditions.
The existing single-condition path is unchanged.

The behavioral comparison is limited to this converter's mixed, single-group, and empty conditions.
The branches implement the required production change earlier, while the base rollout's added regression tests provide continuing checks of the \mbox{two query methods}.

\subsection{DeepAgents: Incomplete Implementation After the First File Operation}\label{appendix:case-deepagents}

\texttt{ibragim-badertdinov/}\allowbreak\texttt{langchain-ai\_\_\allowbreak{}deepagents-3866} reports that \texttt{GLOB\_TIMEOUT} fails to bound wall-clock duration because executor-context exit waits for the running operation.
The patch must remove this blocking cleanup from the timed call.

In the DeepSeek V4 Flash base rollout, state~5 is the earliest branch point with a resolved branch.
Branch~2 from this state resolves the issue in one turn.
Branches~1 and~4 declare a shared executor without connecting it to the timed call; branch~3 writes only a reproducer.

These declarations and the reproducer each complete a file operation without error, so the branch stops immediately under the protocol even though the required implementation remains incomplete.
The case shows how stopping after the first completed \texttt{edit} or \texttt{write} can leave an intermediate change as the final branch patch.

At turns~5--6, the base rollout reads the implementation.
The issue and earlier read already contain the blocking-exit diagnosis.
At turns~7--8, a reproducer supplies timing evidence: a 3.00-second call despite a 0.5-second timeout.
Turn~9 says, \lq\lq{}Confirmed the bug. Now let me fix it,\rq\rq{} but rereads the implementation before the turn~10 edit.
That edit first resolves the issue, and the base rollout terminates resolved at $T=21$.

\subsection{Promptfoo: An Editing Mistake Before First Resolution}\label{appendix:case-promptfoo}

\texttt{ibragim-badertdinov/}\allowbreak\texttt{promptfoo\_\_\allowbreak{}promptfoo-9313} requires a maximum evaluation-table page size of 1,000 for ordinary requests while preserving full-table CSV and JSON exports.
Excessive non-export limits must fail validation.

The DeepSeek V4 Flash base rollout first has a resolved branch at state~7.
The inspected states~30 and~31 both have base rollout patches that do not resolve the issue.
Sampled reliability drops from $3/4$ to zero.
The base rollout first resolves the issue at turn~39 and terminates resolved at $T=131$.

At turn~31, a \texttt{sed} range command inserts replacement text once per selected line, producing 18 declaration copies and 594 added lines.
The base rollout restores a backup at turn~37, separates the surrounding file content at turn~38, and reconstructs one replacement block at turn~39.

Three branches from state~30 resolve the issue using the same small schema replacement.
None from state~31 resolves the issue, and all retain the damaged tracked patch.
Replacement attempts fail to find the old text or encounter multiple matches; other edits affect only a temporary replacement file.

Commands, diffs, and reconstruction show added recovery work between the editing mistake and the first resolving base patch.
The reliability drop accompanies damage to the source text on which edit-only continuations operate.
The base rollout patch is non-resolving on both sides of the transition.
Four unresolved branches do not prove that resolution within the budget was impossible.

\subsection{Verl: Checking Tensor Dimensions Before the First Edit}\label{appendix:case-verl}\label{paragraph:verl-uncertainty}

\texttt{ibragim-badertdinov/}\allowbreak\texttt{verl-project\_\_\allowbreak{}verl-6506} requires \texttt{preprocess\_bshd\_engine} to retain the extra top-k dimension of distillation inputs in output and padding buffers while keeping position IDs two-dimensional.

The DeepSeek V4 Flash base rollout first has a resolved branch at state~9.
Inspected state~11 has an empty, non-resolving tracked patch, but one of its four branches resolves the issue in one turn.
The base rollout first resolves the issue at turn~19 and terminates resolved at $T=29$.

At turn~12, recorded reasoning questions the nested tensor's shape, while the outward message claims a clear understanding.
The action rereads four lines.
Experiments at turns~13--15 establish the ragged dimension and expose an incompatible position-ID expansion.
The first production edit occurs at turn~19.

Branch~1 from state~11 changes only the production utility, retaining the extra buffer dimensions while keeping position IDs two-dimensional.
It resolves the issue in one turn; both top-k and existing one-dimensional tests pass.

The branch implements the required dimensional distinction before the first base edit.
The base rollout's subsequent experiments provide useful evidence about dimension handling; the comparison concerns the checks between state~11 and first resolution at turn~19.

\subsection{Coral: Repeated Inspection After a Commitment to Edit}\label{appendix:case-coral}\label{paragraph:coral-hesitation}

\texttt{ibragim-badertdinov/}\allowbreak\texttt{withcoral\_\_\allowbreak{}coral-1186} requires the OpenAPI importer to treat \texttt{additionalProperties: false} as a closed object while preserving schema-valued maps.
It must distinguish schema-valued inputs from boolean values.

The DeepSeek V4 Flash base rollout first has a resolved branch at state~3.
Inspected state~27 has four resolved one-turn branches.
The base rollout first resolves the issue at turn~32 and terminates resolved at $T=155$.

At turn~27, the base rollout identifies the incorrect map branch and says, \lq\lq{}Let me implement the fix.\rq\rq{}
It rereads overlapping parts of the inspected implementation at turns~28--30.
Turn~30 announces, \lq\lq{}Now I'll apply the fix to the schemas.rs file,\rq\rq{} but issues another read.
Turn~31 transforms text in a pipeline without writing the source.
The actual replacement follows at turn~32.

All four branches from state~27 implement the boolean-versus-schema distinction in the production importer.
Each resolves the issue in one turn, for a path length of $28$, without further reads or tests.

The messages and actions document repeated inspection between the stated edit plan at turn~27 and the first resolving edit at turn~32.
The turn~31 pipeline then transforms text without saving it.
The base rollout continues with further work, including testing, before terminating at $T=155$.

\subsection{Ironclaw: Losing a Resolving Patch During Continued Revision}\label{appendix:case-ironclaw}

GPT-5.6 Sol's Ironclaw rollout illustrates how continued revision can turn a resolving base patch into an unresolved final patch.
\texttt{ibragim-badertdinov/}\allowbreak\texttt{nearai\_\_\allowbreak{}ironclaw-3735} requires a WebUI-facing run-state facade with ownership checks, sanitized errors, and a stable response that excludes internal state.
The base rollout first resolves the issue at turn~12, but terminates unresolved at $T=26$.
All four branches from the earliest branch point, state~11, resolve the issue by supplying the missing validation helper or inlining its error construction.

After resolving states~12--15, an adapter removal at turn~16 leaves multiline \texttt{.turn\_facade} references to a deleted field and causes compilation to fail.
Replacing the remaining identifiers with \texttt{turn\_coordinator} at turn~17 restores resolution.
States~17--20 resolve the issue, establishing recovery before the later regression.

The lasting loss of resolution follows the turn~21 edit, which changes both a gate-replay guard and thread-ID validation.
The agent announces that it will strengthen thread-ID token validation.
The added \texttt{validate\_webui\_token} call precedes \texttt{ThreadId::new}, making blank input return \texttt{Blank} instead of \texttt{InvalidId}.
A retained verifier stdout log identifies a failed invalid-thread-ID assertion: \texttt{Some(Blank)} was returned where \texttt{Some(InvalidId)} was expected.
This diagnostic supports a validation regression in the retained implementation, distinct from the gate-guard edit.

The agent's subsequent local checks pass, but the tracked patch remains unchanged throughout states~21--26.
Each recorded evaluation in this interval reports 21 passing tests and one failure.
The base rollout therefore ends with the validation regression still present, despite having produced and recovered a resolving patch earlier.

\subsection{Lexical: Uncertainty About Control Flow After the Branch Point}\label{appendix:case-lexical}

\texttt{ibragim-badertdinov/}\allowbreak\texttt{facebook\_\_\allowbreak{}lexical-8676} requires Backspace at the start of the first list item to preserve a preceding decorator while allowing the list item to collapse into a paragraph.
The DeepSeek V4 Flash base rollout never produces a resolving patch and terminates unresolved at $T=83$.
Branch~1 from the earliest branch point, state~54, resolves the issue in one turn.
It calls \texttt{\$collapseAtStart} before decorator deletion and preserves the shared \texttt{return} after the decorator-handling block.

After this branch point, the base reasoning at turn~55 states, \lq\lq{}Hmm, I'm not sure about this. Let me look at what happens when we break instead of return.\rq\rq{}
The uncertainty concerns whether to invoke collapse handling directly or leave the loop and rely on the later selection-handling path.
The accompanying command rereads the decorator block in \texttt{LexicalSelection.ts}; turn~56 reads the same block again.
The edit at turn~58 uses \texttt{break}, leaving collapse handling until after native selection modification.
At turn~60, the reasoning says, \lq\lq{}Hmm, this is getting complicated.\rq\rq{}
It reconsiders whether that modification leaves the selection collapsed, then runs list-item tests.

A later self-authored test exposes an unavailable \texttt{domSelection.modify} call.
The base switches to a direct \texttt{\$collapseAtStart} call at turn~76, but its final patch has also removed the shared \texttt{return} retained by the resolving branch.
The terminal evaluator records 9 passes and two failures.
The reasoning and actions document uncertainty about a specific implementation choice after the branch point.
They do not establish uncertainty as the sole cause of terminal failure, and the subsequent tests \mbox{provide useful feedback}.

\subsection{MikroORM: Repeated Inspection and Narrow Patch Scope}\label{appendix:case-mikroorm}

\texttt{ibragim-badertdinov/}\allowbreak\texttt{mikro-orm\_\_\allowbreak{}mikro-orm-7799} concerns metadata lost when a migration rewrites a schema snapshot.
The patch must preserve the required snapshot metadata.

This DeepSeek V4 Flash rollout also documents unnecessary hesitation after a resolving branch becomes available.
Branch~4 from state~48 implements a metadata merger, including table and column comments, and resolves the issue in one turn.
The base reasoning at turn~52 instead concludes, \lq\lq{}Let me implement the fix now,\rq\rq{} but the action only reads code.
At turn~57, it states, \lq\lq{}Now I have the full picture. Let me implement the fix.\rq\rq{}
The accompanying \texttt{sed} command only rereads the body of \texttt{storeCurrentSchema} in \texttt{Migrator.ts}; its output is an exact subset of the turn~54 read, with no intervening source edit.
The base writes a patch file at turn~59; after separate patch-application and tool failures, the first tracked source change occurs \mbox{at turn~67}.

Here, unnecessary hesitation denotes the duplicate inspection after an explicit decision to implement.
It does not imply that all surrounding reads were redundant: checks of imports and column types add context.
Nor does expressed readiness establish knowledge of a complete resolving patch or show that the delay caused terminal failure.
The scope of the eventual patch and tests provides \mbox{a separate observation}.

The DeepSeek V4 Flash base rollout copies missing column comments into the introspected schema.
Its turn~78 test checks only \texttt{notesColumn.comment}.
This passes at turn~80, followed by 24 existing migration tests at turn~81.
The base rollout declares completion at turn~90.

The base rollout never resolves the issue and terminates unresolved at $T=90$.
The final evaluator records 25 passing tests and one failing target.
The self-authored test confirms preservation of the column comment but does not establish that the full snapshot requirement is met.

State~12 is the earliest branch point with a resolved branch.
Branch~1 removes the database-introspection input and invokes the existing \texttt{storeCurrentSchema()} path, deriving the snapshot from entity metadata.
It resolves the issue in one turn, for a path length of $13$.

The base edit and test focus on a column comment, whereas the resolving branch uses the full-snapshot path.
The logs do not identify the exact remaining metadata discrepancy.

\subsection{Hermes Desktop: A Validation Expectation That Conflicts with the Requirement}\label{appendix:case-hermes}

\texttt{ibragim-badertdinov/}\allowbreak\texttt{fathah\_\_\allowbreak{}hermes-desktop-249} requires hierarchical YAML lookup to return an unquoted value and offsets spanning the raw source value, including surrounding quotes.
The value and source span have different quoting requirements.

The DeepSeek V4 Flash base rollout implements indentation-aware lookup and fixes a regular expression matching newlines and a search accepting grandchildren as direct children.
Its source span for a quoted value selects only the interior of the quotes.
The turn~33 quoted-replacement test expects old quotes to remain; turn~39 retains that expectation.
At turn~40 it reports all 32 edge-case checks passing.
The checks accept a span interpretation that conflicts with the requirement.
The base rollout never resolves the issue and terminates unresolved at $T=44$.

State~4 is the earliest branch point with a resolved branch.
Branch~1 first resolves the issue after four branch turns, for a path length of $8$.
Its resolving patch returns a source span including \mbox{the surrounding quotes}.

Executing the recorded added function definitions independently returns spans $[10,18)$ for the branch and $[11,17)$ for the base rollout on \texttt{provider: "openai"}.
The branch selects the quoted raw value; the base rollout selects its interior.
A nested \texttt{config.name} input shows the same difference.
The final evaluator records 15 passes and one failure.
The function-level comparison directly shows the span mismatch, while the self-authored check preserves an incorrect interpretation \mbox{of the requirement}.

\clearpage

\end{document}